# bpfix-adversarial: scoring eBPF verifier diagnostics against developers' fixes

## Authors

Seke Kazuru
ORCID: https://orcid.org/0009-0002-4099-1059
Email: kazuruuni@gmail.com

## Abstract

When the Linux kernel verifier rejects an extended Berkeley Packet Filter (eBPF) program, the location named in its terminal error often differs from the source location at which the missing safety obligation should have been established. We present bpfix-adversarial, a Python evaluation harness that scores where eBPF diagnostic tools point against the lines that developers changed to fix the program, and checks whether that answer holds under program rewrites that the verifier still checks. On all 75 cases of upstream bpfix's main split, scored against the lines each developer's fix changes, bpfix's primary location, its arrow, is on the fix in 34 of 74 scorable cases, against 7 expected for a random line. bpfix's arrow always names the line where the kernel verifier stopped, so this result belongs to the verifier; bpfix's own contribution is in its labels, one of which is on the fix in 50 cases, against 13 for as many random lines. On five rejections fixed in public projects, a bpfix label reaches the fix in 4. Under padding that the verifier processes, no tool's reported line moves off the fix. The scores come from one kernel pin, and there is no formal proof that pads and renames preserve semantics. bpfix-adversarial thus lets builders of eBPF diagnostic tools measure, against the fixes developers actually made, how much their tool adds to the line where the verifier stopped.

## Keywords

eBPF; verifier; diagnostic localization; metamorphic testing; bpfix; software testing

## Metadata

| Nr | Code metadata description | Metadata |
| --- | --- | --- |
| C1 | Current code version | v1.1.0 |
| C2 | Permanent link to code/repository used for this code version | https://github.com/kazuru-chidumbwe/bpfix-adversarial/tree/v1.1.0 |
| C3 | Legal code license | MIT License (LICENSE, LICENSE.txt) |
| C4 | Code versioning system used | Git |
| C5 | Software code languages, tools, and services used | Python 3.10+; Clang with BPF target; bpftool/libbpf; Linux kernel eBPF verifier; Python unittest; laboratory replay of the upstream bpfix CLI (Rust), Pretty Verifier (Python) and PREVAIL (C++) through reporter adapters |
| C6 | Compilation requirements, operating environments, and dependencies | Offline workflow: Python 3.10+ stdlib only (pip install -e .). Optional extras: .[lab] (paramiko), .[dev] (coverage); |
| | | see docs/DEPENDENCIES.md. Laboratory workflow: Linux with eBPF support, Clang, bpftool, and the pinned Debian 13 environment documented in docs/LAB-PIN.md; the developer-fixed pipeline also needs the pin's kernel headers and the loader in tools/wildload.c (docs/LAB-RUN-WILD.md). External reporters are used at the commits recorded in their adapters' provenance. |
| C7 | If available, link to developer documentation/manual | https://github.com/kazuru-chidumbwe/bpfix-adversarial/tree/v1.1.0#readme; docs/; CODE_METADATA.md |
| C8 | Support email for questions | kazuruuni@gmail.com |

# 1. Motivation and significance

Every extended Berkeley Packet Filter (eBPF) program must pass the Linux kernel verifier before it can be loaded [1–3]. That check only asks whether the program is safe to load, using abstract interpretation of its instructions, and not whether the program does what its author intended, which functional-verification tools such as DRACO target [4]. When verification fails, the verifier reports a rejection site together with a diagnostic message, and that site can differ substantially from the source location at which the missing safety obligation should have been established.

This discrepancy arises in common failure patterns, including missing null checks on the pointer that a map lookup returns, lost packet-pointer provenance, insufficient scalar bounds, and incomplete packet-range checks. Zheng et al. describe this mismatch as the diagnostic gap and show that improved localization can increase the number of successful one-shot large language model (LLM) repairs from 22 to 38 of the 75 bpfix-bench failures [5]. However, repair performance on observed failures leaves an important open question for tool builders: how often does a diagnostic name the line that a developer actually changed, and does it still do so after rewrites that keep the rejection?

bpfix-adversarial is an open-source evaluation harness for answering this question [6]. On the 75 cases of upstream bpfix's main split it scores each reporter against the lines that the developer's own fix changes, with a chance baseline and a second oracle read from the verifier's state. It also applies padding, renaming and rewrites that the verifier checks to those programs, with a control that shows whether a stale location would be detected. The harness also constructs marked rejecting mutants and accepting controls of its own, in which the injected fault is the scoring target.

The artifact targets reproducible, controlled evaluation rather than universal claims about verifier behavior. Scores on the harness's templates and on the upstream cases use a pinned Debian 13 laboratory host, Testbed A (Intel Core i3-3220, kernel 6.12.86, Clang 19.1.7, bpftool 7.5.0).

## 1.1 Adjacent tools

SpecCheck and Veritas fuzz the verifier against a safety specification checked by satisfiability modulo theories (SMT) solving to identify verifier misbehavior [7]. Range analysis, state embedding, structured program generation and formal analysis of abstract operators target verifier soundness, precision or logic bugs [8–13]. Huang et al. survey memory-safety challenges across the eBPF ecosystem, including verifier limitations [14]. These efforts evaluate verifier soundness or precision; bpfix-adversarial instead evaluates where reported diagnostic locations point.

PREVAIL offers userspace abstract interpretation [15]; it reports the source line of the first assertion it cannot prove, so the harness scores it as a reporter (Section 3.1).

Diagnostic tooling is more closely related, since Pretty Verifier maps verifier failures back to C source and provides explanations or repair suggestions [16], and tools such as bpfvv similarly improve the readability of rejection diagnostics [17]. Pretty Verifier's evaluation checks whether it reports the error's source line in 406 fuzzer-generated programs, and a stress test on its handler test cases finds that line stable when newlines and print calls are inserted [18], whereas this harness scores against the lines that developers changed. bpfix focuses on improved localization and repair utility on its benchmark failures [5]. Classic spectrum-based fault localization ranks statements from passing and failing runs [19,20], and evaluations of fault localization on real faults score against developer patches [21], as this harness does. Related work on blaming static errors and finding minimum type-error sources asks a similar “where should the error point?” question [22,23]; we ask it for eBPF verifier diagnostics under rewrite.

Padding and renaming follow metamorphic-testing practice [24–26], also used to stress verifier robustness [27], and identifier renaming is a meaning-preserving change of the kind studied for neural program models [28,29]. The closest software-engineering precedent is Statfier, which applies semantic-preserving transformations to static-analyzer inputs and flags reports that change between a program and its variants [30]; it checks consistency across variants without an independent oracle for where a report should point. We found no prior work that scores eBPF diagnostics against developers' fixes under rewrites that the verifier checks. Table A.2 in Appendix A compares bpfix-adversarial with the nearest adjacent research layers.

# 2. Software description

## 2.1 Architecture and workflow

bpfix-adversarial is a Python package with companion scripts for mutant generation, laboratory capture, scoring, and report emission [6]. The 75 cases of upstream bpfix's main split are vendored with their buggy and fixed sources and captured on the same pin. The workflow also includes hand-authored eBPF templates representing null-pointer, pointer-provenance, scalar-range, and packet-bounds obligations, from which the generator creates marked rejecting mutants and applies source-level padding and identifier-renaming transformations.

The laboratory-capture path compiles each program with Clang and loads it through bpftool -d [31], preserving verifier diagnostics and environment metadata. Reporter adapters derive source locations from the program source text (SourceComment, a source heuristic), source maps present in captured verifier logs (VerifierState, the line at which the verifier stopped), or stamped logs processed by an offline replay of the upstream bpfix command-line interface (CLI). The scoring layer compares reported locations with the developer's fix or the template's injection marker.

Figure 1 shows this pipeline, in which the package separates case generation, diagnostic capture, reporter execution, and scoring so that additional reporters or transformation families can be evaluated without changing the scoring rules.

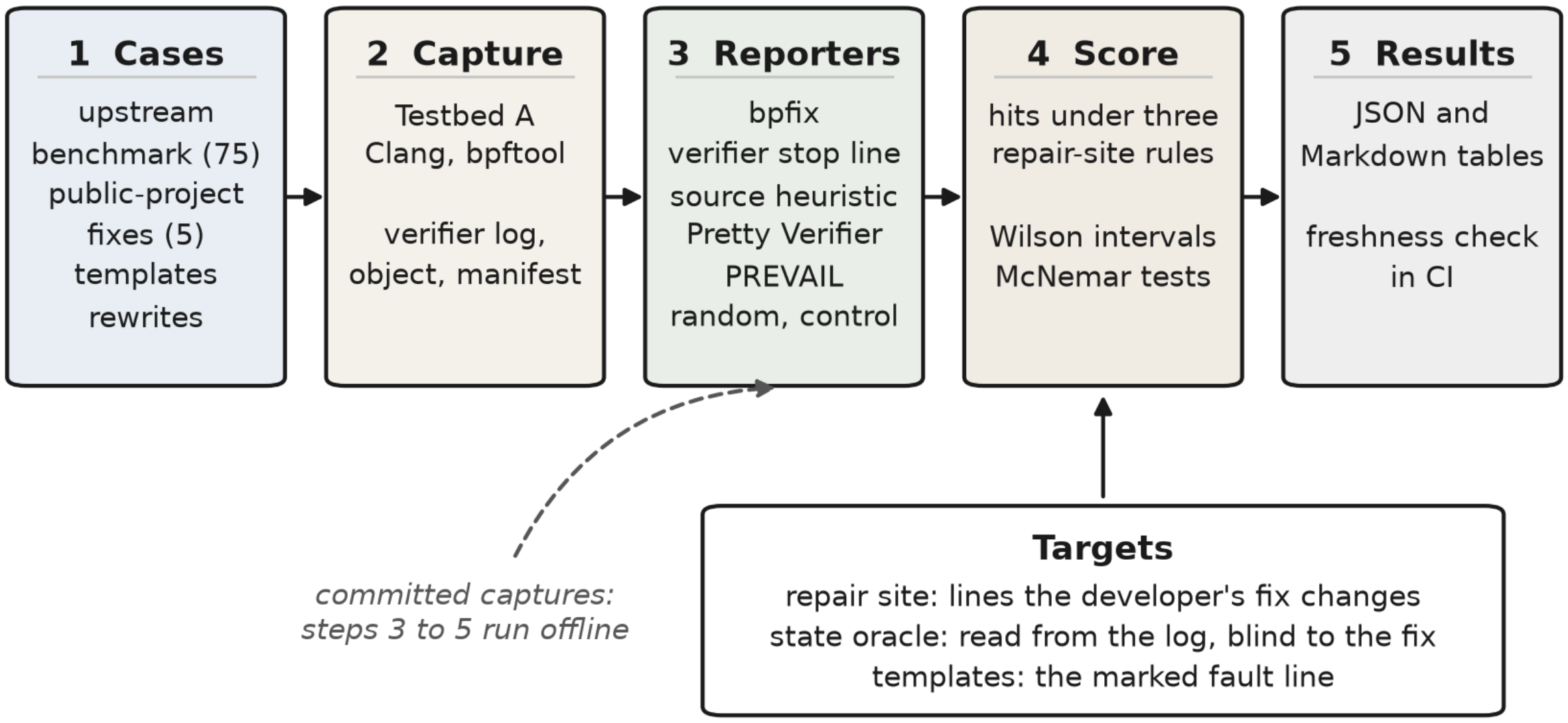

*Figure 1. bpfix-adversarial pipeline with laboratory capture, reporter replay, and scoring against the developer's fix or the template's construction-time injection marker.*

## 2.2 Inputs, transformations, and reporters

The primary inputs are the buggy and fixed sources of the upstream cases, marked mutant C sources, and captured verifier logs. Three further rewrites wrap the stop statement in a multi-line macro, move a guard into an inlined helper, or split a compound guard, in both the buggy and the fixed program. A rewritten pair is kept only if the verifier still rejects its buggy program and accepts its fix. The Python SourceComment matchers carry the same match strings as bpfix's seven Rust check-recognition helpers at the pinned commit. A test checks these strings against the vendored Rust source and compares the Python outputs with outputs recorded from the Rust predicates on a fixed set of 20 inputs; this is a spot check, not an equivalence proof. The surrounding pipeline is not identical to upstream bpfix, because we match on raw C and take the first top-down hit, whereas bpfix works from the source comments in the verifier log.

## 2.3 Scoring contract and marker convention

Upstream cases are scored against a repair site, the set of lines that the developer's fix changes, under three rules (Table A.1), computed from each buggy and fixed pair. For an inserted line the changed lines are the lines on both sides of the insertion point; the second rule adds the nearest executable line above and below each changed line, and the third takes each changed region as git diff groups it. A uniformly random executable line gives the chance baseline as an expected hit count, a control reporter that repeats a fixed line number checks that a rewrite test can detect movement, and rates carry Wilson 95% intervals [32]. A second oracle, read from the verifier's log alone and blind to the fix, traces NullablePointer and PacketBounds rejections back to where the proof was lost.

Each template mutant carries a marker comment for the construction-time injection span and, when needed, one for the terminal-or-use span. Both are author-assigned evaluation markers, not claims about the verifier's semantic proof-loss location, and the primary template score asks whether a reporter's main source location equals the first executable line of the injection span. Parsing and missing-prediction rules are in Table A.3.

## 2.4 Installation, interfaces, and extensibility

The artifact is available at https://github.com/kazuru-chidumbwe/bpfix-adversarial under the MIT License; this paper cites release tag v1.1.0 [6].

The tagged tree ships a 126-test suite and an offline smoke target (Table 1). Measured with coverage.py on the cited release, statement and branch coverage is 86% for the package and 62% with the laboratory scripts included. GitHub Actions runs the suite together with version-sync, line-ending and committed-result freshness checks on Linux and Windows, and all jobs pass on the cited release. The offline workflow needs no third-party package.

Adding a diagnostic means mapping a verifier log, or the program source, to a primary line and an optional rendered message, then calling the shared scorer. A new reporter is one module and one registry line, with methods that replay the tool on a captured case, record its version and any input transformation, and parse its stored output into a primary line and labels, and every scorer then includes the new reporter. Two tools by other authors are added this way. Pretty Verifier [16] is a Python tool that reads the log, the C source and the object, and PREVAIL [15] is an independent C++ verifier that reads only the object. Their adapters are 90 and 73 lines, each with its test and without a change to the scorer or the core package.

*Table 1. Primary software entry points.*

| **Capability** | **Entry point** |
| --- | --- |
| Install package and declared dependencies | `pip install -e .` |
| Unit tests | `python -m unittest discover -s tests -q` |
| Offline smoke (Makefile) | `make smoke` |
| Rescore the upstream cases, rewrites and state oracle from committed captures | `make natural` |
| Laboratory capture (Linux) | `python tools/lab_capture_via_env.py` |
| Generate rewrites of the upstream cases | `python tools/gen_upstream_metamorphic.py`, `python tools/gen_main75_rewrites.py` |
| Replay a registered reporter on captures | `python tools/replay_reporter.py --reporter <name> --captured <dir>` |
| Generate marked mutants | `python tools/generate_mutants.py` |
| Add a reporter | `docs/ADDING-A-REPORTER.md` |
| Scoring rules, protocol and state oracle | `docs/METRICS.md`, `docs/MAIN75-PIN-PROTOCOL.md`, `docs/STATE-ORACLE.md` |

# 3. Illustrative examples

Sections 3.1 to 3.3 score every reporter on all 75 cases of upstream bpfix's main split and on five rejections fixed in public projects, and Section 3.4 illustrates the instrument on its own templates, whose pad repeats are not independent semantic cases. Throughout this section, ACCEPT and REJECT denote verifier load outcomes.

On the pinned upstream main split, called main75 below as in the artifact, we classify each case as upstream bpfix itself does, by mapping the error identifier (ID) in the case's committed diagnostic to the obligation that upstream's classifier declares for that ID [6]. On that classification the four obligation families the templates exercise account for 47 of the 75 cases, and the remaining 28 fall in seven obligations the harness does not template (Table 2).

*Table 2. Upstream bpfix's own obligation classification of main75, by error ID at the pinned commit; label coverage, not a behavioral sample.*

| Upstream obligation | Cases | Share of main75 |
| --- | --- | --- |
| NullablePointer | 20 | 27% |
| PacketBounds | 11 | 15% |
| PointerProvenance | 9 | 12% |
| ScalarRange | 7 | 9% |
| Seven other obligations (ContextAccess 6, ReferenceLifecycle 5, StackInitialized 5, EnvironmentCapability 4, TypeContract 4, DynptrSafety 2, HelperArgument 2) | 28 | 37% |
| Total | 75 | 100% |

## 3.1 Localization on upstream's main75 cases

Every case of upstream's main split was captured on Testbed A in its buggy and fixed version, and all 75 buggy programs REJECT and all 75 fixed programs ACCEPT. One fix changes only the value of a #define, and the protocol counts no preprocessor line as a repair site. The other 74 cases are scored, each against the lines its own fix changes under the three rules. No reporter reads the fixed program. The cases are independent of this harness but not of bpfix, because its authors wrote all of them, 40 as hand-written canaries and 35 by placing a bug into a program from a real project, so a high score for bpfix on them is expected and is not evidence for bpfix. The tools are scored at the versions captured on Testbed A, bpfix 0.1.9 (commit 81d97e4), Pretty Verifier at commit 0f8875a and PREVAIL v0.2.6-23-g3211393d, all earlier than the fixes reported in Section 4.

Table 3 gives the hits, and the four reporters that locate the rejected statement (bpfix, VerifierState, Pretty Verifier and PREVAIL) land on the repair site at least twice as often as a random line under every rule. bpfix's arrow is on the repair site in 34 of 74 cases against 7.0 expected by chance, and it names the same line as VerifierState in every case, because the arrow marks the rejected statement, as bpfix's design intends [5]. This result therefore belongs to the kernel verifier's own stop line, and what bpfix adds to that line is in its labels. bpfix names 2.2 lines per case on average (its arrow and labels), and one of them is on the repair site in 50 of 74 cases, against 13.1 for as many random lines. The gain is largest for NullablePointer, where the arrow is on the site in 6 of 20 cases and a label in 16. SourceComment, scored here against a fix it cannot see, hits 9 of 74, close to the random line, because it names a line only when the source holds a check it recognizes.

*Table 3. Hits on a repair site, Testbed A, for the 74 upstream cases and the 5 public-project cases under the three repair-site rules, with the Wilson 95% interval for the upstream changed lines. Rows give each reporter's primary location, and for bpfix also any of its labels. Random line: expected hits of one uniformly random executable line. Random lines: expected hits of as many random executable lines as bpfix names in each case.*

| Reporter | Upstream: changed lines | Upstream: within one line | Upstream: whole change | Public: changed lines | Public: within one line | Public: whole change |
|---|---|---|---|---|---|---|
| bpfix | 34 (0.35–0.57) | 44 | 38 | 2 | 3 | 2 |
| bpfix, any label | 50 (0.56–0.77) | 64 | 54 | 4 | 4 | 4 |
| VerifierState | 34 (0.35–0.57) | 44 | 38 | 2 | 3 | 2 |
| PREVAIL | 29 (0.29–0.51) | 40 | 34 | 1 | 1 | 1 |
| Pretty Verifier | 27 (0.26–0.48) | 35 | 31 | 2 | 2 | 2 |
| SourceComment | 9 (0.07–0.22) | 11 | 10 | 0 | 0 | 0 |
| Random line | 7.0 | 14.7 | 10.2 | 0.19 | 0.36 | 0.37 |
| Random lines, as many as bpfix names | 13.1 | 24.9 | 17.3 | 0.47 | 0.80 | 0.79 |

The result does not rest on upstream's hand-written programs, because on the 34 scored bugs that upstream placed into programs taken from real projects, bpfix's arrow is on the repair site in 11 (0.19–0.49) against 1.85 expected by chance, and a label in 21 (0.45–0.76) against 3.7 for as many random lines. Pretty Verifier reaches 8 (0.12–0.40) and PREVAIL 10 (0.17–0.46), and on these 34 cases alone bpfix differs significantly from none of the other reporters. On all 74 cases, an exact McNemar test [33] separates bpfix from Pretty Verifier (7 cases against 0, Holm-adjusted $p = 0.03$) and from SourceComment (Holm-adjusted $p < 0.001$), but not from PREVAIL (6 against 1, Holm-adjusted $p = 0.13$). The Holm family is bpfix's three comparisons, with Pretty Verifier, PREVAIL and SourceComment.

Failures that occurred naturally are scarce, and the five public-project cases are failures that neither this project nor bpfix's authors wrote. A search of public eBPF projects found 5,027 candidate fix commits, of which 477 reached the build step on Testbed A, and only 5 rejected at the parent and accepted at the fix, one each in bcc, tracee, landscape, parca-agent and inspektor-gadget. On them bpfix's arrow is on the repair site in 2, against 0.19 for a random line, and a label in 4, against 0.47 for as many random lines.

These five are too few for a rate, but they repeat the upstream pattern, since in two of the three cases where bpfix's arrow misses the fix, one of its labels reaches it.

## 3.2 A second oracle from the verifier's state

A developer may fix a program away from where the verifier's proof was lost. The state oracle, which never sees the fix, finds a site in 30 of the 31 NullablePointer and PacketBounds cases and agrees with the repair site in 22, in 17 of 19 NullablePointer cases and in 5 of 11 PacketBounds cases. Agreement is lower for PacketBounds because developers often add a packet bound at the point of use.

## 3.3 Stability under rewrites

The padding and renaming of Section 3.4 were applied to the upstream programs with volatile pads, which the verifier processes. Padding goes before the stop statement, which is not possible in 9 cases, so 66 programs are padded, one of them the unscored case. The processed-instruction count changes in 65 of the 66 at each pad length. In the other, the compiler moves a load through the unchecked pointer above the pad, so the verifier rejects before reaching it; that case is among the 65 scored padded pairs, and bpfix's arrow misses it with and without padding. On the 65 scored padded pairs, padding by 8 or 32 operations changes none of the hits of the four reporters that locate the rejected statement (bpfix and VerifierState keep 33 of 33, PREVAIL 28 of 28 and Pretty Verifier 26 of 26). A control that repeats bpfix's original line number loses all 33 of its hits, so the test detects a stale location. Renaming moves no line of the reporters that locate the rejected statement; SourceComment, which reads names, loses 4 of its 5 hits.

The 31 macro-wrapped and 43 inlined-guard pairs that pass the verifier check change none of the four reporters' hits under the changed-lines rule, and SourceComment loses 1 of 8 under the inlined guard. Placing the same eight lines of padding before the stop statement of both programs gives 67 pairs. It costs bpfix 9 hits and gains it 1, and costs Pretty Verifier and PREVAIL about as much. In each of bpfix's 9 lost cases the fix inserts a guard directly above the stop statement, so the changed lines, which take the lines on both sides of an insertion, include that statement. With the pad between them, the repair site no longer includes the statement that bpfix still names, so the repair site moves rather than the report.

## 3.4 Checks on the harness's own templates

On Testbed A, the four hand-authored rejecting templates, one per obligation family in the first four rows of Table 2, all reject and the six accepting controls all accept. Clang at optimization level -O2 removes the templates' scalar padding as dead code, so template padding shifts source line numbers without stressing the verifier's abstract interpreter. The verdict, the processed-instruction count, the reject message and the verifier-listed instruction sequence are identical across pads and renames once the kernel address that the loader patches into the map-reference instruction is masked, so padding and renaming change source line numbers and identifiers, not the program the verifier processes on this pin. As a check of the distance measure, two synthetic reporters under the pad sweep score 0/6 and 6/6 when forced to predict the line before the terminal-or-use line versus the injection line (Figure 2a).

The PointerProvenance template does not exhibit the diagnostic gap on this pin, because the verifier rejects the exclusive-or (XOR) on the pointer inside the injection span and never reaches the marked dereference. All ten rejecting-row SourceComment outcomes are fixed by construction rather than by the heuristic's judgment, so the template inset contains no informative test of the SourceComment heuristic;

the upstream cases provide one (Section 3.1). In seven further pairs of rejecting template programs that differ only in the operand of a null-check-shaped line that the verifier does not credit, bpfix's rendered diagnostic changes in 5 and its arrow in none. On a separate Ubuntu 24.04 host (kernel 6.8), the 16 template captures were recompiled and loaded with and without their marker comments, and the verdict, the normalized log body and the SourceComment line matched in 16 of 16 pairs.

At the pinned commit, bpfix's SourceComment null-check heuristic accepts an if line that contains a structural pattern (null, == 0, != 0) or one of four bang-prefixed names (!tmp, !val, !ptr, !value) [5]. An idiomatic if (!entry) matches neither, so in the bang form any identifier outside the list flips recognition, which a $4 \times 8$ matrix of brittle versus idiomatic name pairs shows (Figure 2b). A helper-anchored rule, which recognizes the check by the kernel helper call that may return a null pointer, such as the map lookup, is unaffected, because renaming never changes a helper's name. In the laboratory captures the renamed NullablePointer programs are accepted by the verifier, so upstream bpfix is never invoked on them; the matrix is a boundary of the predicate, not an observed localization failure.

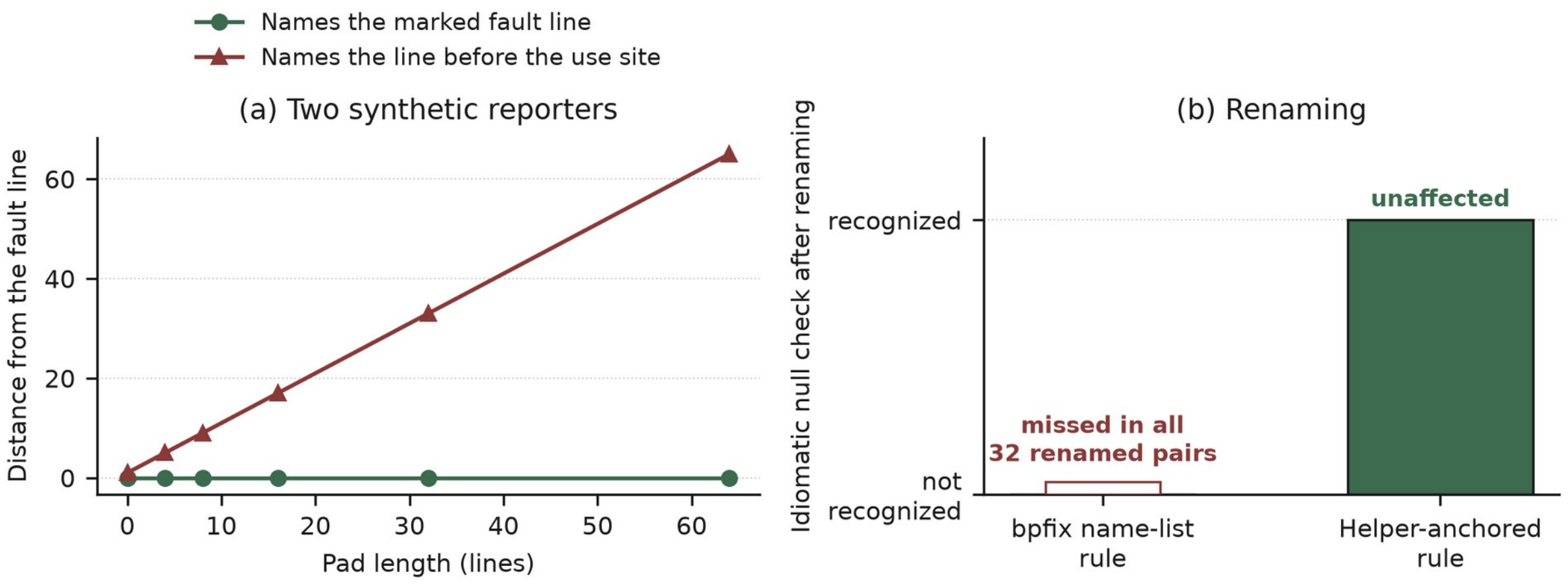

*Figure 2. (a) Synthetic reporter models under padding (0–64); (b) rename recognition break under bpfix's name-list rule versus a helper-anchored rule.*

# 4. Impact

bpfix-adversarial enables authors of eBPF diagnostic tools to measure agreement between reported diagnostic locations and developers' own fixes, against chance and under rewrites that the verifier checks, without claiming verifier unsoundness. In the upstream result the verifier's own stop line already reaches the fix in 34 of 74 cases, so a tool's value lies in what it adds to that line.

Much LLM-based automated program repair assumes perfect or otherwise given fault localization [34]; a harness that measures localization against developers' fixes is therefore complementary to repair studies and does not itself estimate repair rates.

Scoring the three tools also exposed faults in each of them, and minimal reproductions were reported to the maintainers [35–37]. PREVAIL now rejects context accesses through a shifted context base, as the Linux verifier does (pull request 1259), and it no longer refuses compile-once-run-everywhere (CO-RE) reads of a flexible array member (pull request 1258) [37]. Pretty Verifier fixed its line lookup and its misreading of the summary lines that bpftool appends as the error (commits d2532fe and e6863ac) [36]. Upstream bpfix fixed all five reported faults (pull requests 8, 9, 11, 12 and 13; version 0.1.15) [35].

# 5. Conclusions

We release bpfix-adversarial, a pinned-environment evaluation harness that scores where eBPF verifier diagnostics point against the fixes that developers made and checks whether that answer survives padding, renaming and other rewrites that the verifier checks [6]. On the 74 scored upstream cases, bpfix's arrow is on the developer's repair site in 34, against 7.0 expected for a random line, a result that belongs to the verifier's stop line, and one of its labels in 50, against 13.1 for as many random lines. Both stay well above chance under all three rules, and five rejections fixed in public projects show the same pattern. The reporters that locate the rejected statement keep naming it under padding and verifier-checked rewrites, whereas a control that repeats a fixed line loses its hits. Scoring diagnostics against developers' fixes, with the verifier's own stop line as the baseline to beat, turns the question of where an eBPF diagnostic should point into a measurement that any tool builder can repeat.

## 5.1 Limitations

The upstream cases are independent of this harness but were written by bpfix's authors, and the five public-project cases are too few for a rate. Their repair site records where a developer edited, which is not necessarily where the verifier's proof was lost; the state oracle checks this only for the 31 NullablePointer and PacketBounds cases. The template evaluation uses four hand-authored rejecting templates, whose padding cases are transformed repeats, not independent semantic samples.

Padding and renaming are designed to preserve relevant behavior, but no formal semantic-equivalence proof is provided, and a verifier ACCEPT establishes load-time safety, not full intent preservation. Results on injected faults need not transfer to real faults [21,38]. Reported localization scores are tied to Testbed A, and no portability claim is made beyond it; comparing the reporters across kernels and compilers is a study in its own right.

CRediT authorship contribution statement. Seke Kazuru: Conceptualization, Methodology, Software, Validation, Writing – original draft.

Funding: None.

Declaration of competing interest. The author declares that they have no known competing financial interests or personal relationships that could have appeared to influence the work reported in this paper.

Data and code availability: The bpfix-adversarial artifact is available under the MIT License at release tag v1.1.0 [6]. Code metadata C1–C8 are provided in the manuscript and repository as CODE_METADATA.md, CITATION.cff, and codemeta.json.

# Appendix A. Supplementary tables

*Table A.1. Definitions used in this paper.*

| Term | Meaning in this paper |
| --- | --- |
| Repair site, changed lines (R0 in the artifact) | For an upstream or public-project case, the lines that the developer's fix changes in the rejected program: lines replaced or deleted, and for an inserted line, the lines on both sides of the insertion point. |
| Repair site, within one line (R1) | The changed lines plus the nearest executable line above and below each changed line. |
| Repair site, whole change (R2) | Each changed region as git diff groups it. |
| State oracle | Source lines read from the verifier's log between the instruction that created the value whose check failed and the rejected statement, which is excluded; defined for NullablePointer and PacketBounds rejections. |
| SourceComment | A source heuristic that applies bpfix's check-recognition rules to the C source and takes the first match from the top. |
| VerifierState | The source line that the verifier's log attaches to the rejected instruction, the line at which the verifier stopped. |
| Injection span (marker: ORACLE_LOSS_LINE) | Author-assigned source span at which the mutant generator inserts or relocates the intended defect. Assigned at construction time, before any diagnostic is run. |
| Terminal-or-use span (marker: ORACLE_REJECT_LINE) | Author-assigned source span at which a terminal or use-site diagnostic is expected to occur when it differs from the injection span. It is neither the kernel-reported rejection site nor a BPF instruction index. |
| Padding/renaming stress | Metamorphic follow-up transformations [24–26]. Renaming changes identifiers while preserving the intended check shape; padding changes source distance while preserving the intended rejection. |
| Controlled mutant | A harness-generated failing program used as a diagnostic test input. The evaluation target is injection-site agreement under padding and renaming, not mutation score or test-suite fault-detection ability [39]. |

*Table A.2. Adjacent research layers and their relation to bpfix-adversarial.*

| Tool or layer | Primary question | Relation to this harness |
| --- | --- | --- |
| Kernel verifier and runtime documentation [1–3] | Is the program safe to load under verifier analysis? | A reported rejection location is the diagnostic output that the harness scores, not a target. |

| Tool or layer | Primary question | Relation to this harness |
| --- | --- | --- |
| SpecCheck / Veritas [7] | Did the verifier accept or reject a program incorrectly relative to an SMT safety specification? | These tools audit verifier decisions against a safety specification. |
| Verifier and operator soundness [8–13] | Are verifier judgments and abstract operators sound or sufficiently precise? | These studies target verifier defects or abstract-operator precision. |
| PREVAIL [15] | Can an alternative static analysis verify eBPF extensions? | PREVAIL is an alternative verifier design rather than a diagnostic-localization evaluation. It is scored here as a reporter through an adapter. |
| Runtime differential fuzzing [40] | Do eBPF runtimes disagree or crash? | The evaluation target is runtime behavior, not diagnostic locations. |
| BRF [41] | Can verifier-accepted programs reach runtime bugs? | BRF investigates runtime behavior after verifier acceptance. |
| bpfix / bpfix-bench [5] | Does improved localization increase repair utility on benchmark failures? | bpfix targets repair utility on benchmark failures. Its main75 cases are scored here against developers' fixes, and bpfix is scored as a reporter (Section 3.1). |
| Rizza et al. (Pretty Verifier) [16] | Can verifier errors be mapped to C source and explained to developers? | The focus is source mapping and diagnostic presentation. It is scored here as a reporter through an adapter. |
| bpfvv [17] | Can verifier rejection diagnostics be visualized to aid debugging? | bpfvv improves readability of verifier logs; no location scoring is reported. |
| bpfix-adversarial (this work) [6] | Does a diagnostic name the line that the developer fixed, and does it still do so under padding, renaming and rewrites that the verifier checks? | Scores every registered reporter by the same rules on the same captures, against the developer's repair site on upstream's cases and against the construction-time injection marker on its templates. |

*Table A.3. Scoring contract.*

| Element | Rule |
| --- | --- |
| Predicted location | Integer source line emitted by a reporter: the SourceComment heuristic line, the VerifierState map line, the bpfix CLI primary location, or the primary line of an external tool's adapter. |
| Path handling | The LINE of a path:LINE map is used whatever the path; a source line carrying no path is not parsed, which is why VerifierState maps are empty on the Ubuntu host. |
| Multi-arrow or no arrow | On the bpfix CLI path the first --> file:LINE is the primary prediction, and its other labeled lines are scored separately; no arrow scores as a miss. |
| Missing prediction | A reporter or parser that produces no parseable source line is scored as a miss, not as a silent pass. |

| **Element** | **Rule** |
| --- | --- |
| Repair-site hit (upstream and public-project cases) | The primary location, or for the label measure any labeled line, is a repair-site line of the same file under the rule in use. A case whose fix changes no code line is excluded, and a reporter with no stored output is pending, never a miss. |
| Intervals and tests | Wilson 95% intervals over distinct cases; exact McNemar tests on paired outcomes, with Holm's adjustment over bpfix's three comparisons. |
| Rewritten pair | Kept only if the verifier rejects the rewritten buggy program and accepts the rewritten fix; repair sites are recomputed from the rewritten pair. |
| Template target | The one-based line number of the first executable line in the injection span, counted in the stored mutant source before preprocessing. |
| Empty injection span | If the span is empty after filtering blanks, comments, preprocessor directives and pad lines (omitted-check seeds), the template target is the last executable line before the marker. |
| Distance (templates) | The absolute difference between the predicted line and the template target. Missing predictions are excluded from distance means and counted separately. |